\documentclass[aps,prx,reprint,superscriptaddress,floatfix,longbibliography]{revtex4-2}
\usepackage{amsmath,amssymb,bm}
\usepackage{graphicx}
\usepackage{xcolor}
\definecolor{RED}{rgb}{1,0,0}
\definecolor{bathorange}{HTML}{E65100}
\usepackage[colorlinks=true,linkcolor=blue,citecolor=blue,urlcolor=blue]{hyperref}

\newcommand{\bE}{\mathbf E}
\newcommand{\bq}{\mathbf q}
\newcommand{\bk}{\mathbf k}
\newcommand{\Tr}{\operatorname{Tr}}
\newcommand{\avg}[1]{\langle #1\rangle}

\newcommand{\ctilde}[1]{\mskip3.5mu\mathaccent"707E{\mskip-3.5mu{#1}\mskip3.5mu}\mskip-3.5mu}
\makeatletter
\providecommand{\xlongequal}[2][]{\ext@arrow 0055{\LongEqualFill@}{#1}{#2}}
\def\LongEqualFill@{\arrowfill@\Relbar\Relbar\Relbar}
\makeatother

\begin{document}

\title{Quantum Geometric Periodic Table in Dressed State Formalism}

\author{Yiyang Jiang}
\affiliation{Department of Physics, The Pennsylvania State University, University Park, Pennsylvania 16802, USA}
\author{Binghai Yan}
\email[]{binghai.yan@psu.edu}
\affiliation{Department of Physics, The Pennsylvania State University, University Park, Pennsylvania 16802, USA}
\affiliation{The Center for Theory of Emergent Quantum Matter, The Pennsylvania State University, University Park, Pennsylvania 16802, USA}
\affiliation{Department of Condensed Matter Physics, Weizmann Institute of Science, Rehovot 7610001, Israel}

\date{\today}

\begin{abstract}
Quantum geometry enters linear and nonlinear responses through the Berry curvature, quantum metric, and their multipoles, suggesting a hierarchical structure. Yet existing semiclassical, density-matrix, and Green's-function formalisms become increasingly complex and difficult to reconcile at higher orders, posing challenges to the systematic derivation of such a hierarchy.
In this work, we propose a dressed-state formalism that, like semiclassical approaches, treats occupations and states separately while retaining a fully quantum-mechanical description. This method enables us to derive a full quantum geometric periodic table for quantum transport, in which the conductivity at every order in the electric field and the lifetime is expressed in terms of Berry curvature multipoles, dressed Berry connection multipoles, and additional Drude contributions. We also reconcile seemingly disparate results for the intrinsic second-order quantum-metric-dipole conductivity by tracing their origins to different relaxation mechanisms. Our work provides a unified and systematic framework for nonlinear quantum geometric responses, with potential extensions to interacting, disordered, and open quantum systems, as well as optical responses.
\end{abstract}

\maketitle

\section{Introduction}\label{sec:intro}
Quantum geometry describes the geometry of quantum states in a parameter space and governs the properties of quantum matter~\cite{provost1980riemannian,berry1984quantal,xiao2010berry,kingsmith1993theory,jiang2025revealing}. In crystals the Berry curvature underlies the anomalous Hall effect~\cite{thouless1982quantized,karplus1954hall,chang1995berry,sundaram1999wave,jungwirth2002anomalous,onoda2002topological,nagaosa2010anomalous}, and the quantum metric the Wannier localization~\cite{marzari1997maximally,souza2000polarization}, flat-band superfluidity~\cite{peotta2015superfluidity,torma2022superconductivity}, and quantum geometric capacitance~\cite{komissarov2024quantum}. Beyond linear order they enter nonlinear optics~\cite{deyo2009semiclassical,moore2010confinement,holder2020consequences} and their dipoles and multipoles drive the nonlinear Hall effect~\cite{sodemann2015quantum,ma2019observation,kang2019nonlinear}, the nonreciprocal magnetoresistance~\cite{wang2021intrinsic,liu2021intrinsic,das2023intrinsic,kaplan2024unification,gao2023quantum,wang2023quantum,jiang2025electrical}, and their higher order counterparts~\cite{lai2021third,liu2022berry,xiang2022third,zhang2023higher,mandal2024quantum,fang2024quantum,farrag2026high}. 
Together these results hint at a hierarchy of quantum geometric responses order by order in the electric field. Yet establishing such a hierarchy rigorously is hard, because the derivations become increasingly complex and hard to reconcile at higher orders.

\begin{figure}[b]
\centering
\includegraphics[width=\columnwidth]{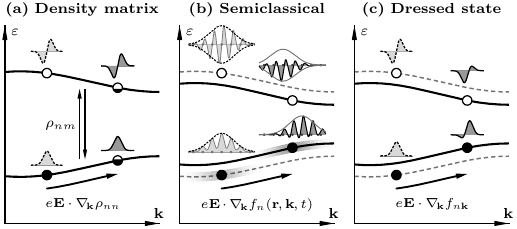}
\caption{Field-driven electron in three pictures. (a) Density matrix formalism with fixed wave function basis with drifting occupation and interband transitions. (b) Semiclassical picture with field deformed semiclassical wave packets with drifting occupation, smearing representing the envelope function. (c) Dressed state formalism with field deformed wave function basis with drifting occupation. }
\label{fig:basis}
\end{figure}

Three formalisms are commonly used: semiclassics, the density matrix, and Green's functions. Semiclassics assumes a phase-space occupation $f_n(\mathbf r,\mathbf k,t)$ and a wave-packet envelope and treats the two separately [Fig.~\ref{fig:basis}(b)]. The quantum geometry enters the wave-packet dynamics from the anomalous velocity and the positional shift~\cite{adams1959energy,chang1996berry,gao2014field}. However, such a semiclassical occupation is not fully quantum~\cite{xiao2005berry,culcer2006geometrical}. A fully quantum description needs a density matrix that contains both intraband shifts of the occupations and interband transitions [Fig.~\ref{fig:basis}(a)]~\cite{aversa1995nonlinear,sipe2000second}; yet this mixes the occupations and the wave functions, so the quantum geometry is less transparent and has to be reassembled at the end. Besides, both semiclassics and density matrix formalisms introduce the lifetime phenomenologically. A more microscopic and self-consistent way needs the self-energy and Green's functions~\cite{parker2019diagrammatic,du2021quantum,michishita2021effects,michishita2022dissipation,ulrich2026quantum}, but they are also laborious to bring into geometric form at higher orders. The three already disagree on the intrinsic second-order conductivity~\cite{kaplan2024unification,das2023intrinsic,xiao2025proper,tang2026absence,guo2026dissipation,shibata2026second,kitamura2026quantum}. Although a few works have tried to compare them~\cite{kaplan2023unifying,xiao2019theory,jia2024equivalence,qiang2026clarification}, a unified framework that allows cross-formalism checks is still needed.

Here we propose a dressed-state formalism that keeps the occupations and the states separate, as semiclassics does, yet is fully quantum [Fig.~\ref{fig:basis}(c)]. In a basis of time-evolving, field-dressed states, the occupations only shift with the field, while the evolution of the dressed states carries the quantum geometric information, with no wave-packet envelope needed. We further show that the dressed velocity splits, as in semiclassics, into dispersion, anomalous-velocity, and pumping parts, which lets us trace the geometric origin of every term order by order and builds a quantum geometric periodic table (Fig.~\ref{fig:recursion}). Replacing the occupation by a quasi-equilibrium one accounts for the self-energy of a coupled fermionic bath; with it we compare the coefficients of the intrinsic second-order quantum-metric-dipole conductivity obtained in different formalisms (Table~\ref{tab:tau0}). Our work offers a unified and systematic framework for solving nonlinear quantum geometric responses from dc to optical frequencies and could be extended to interacting, disordered, and open systems.

\section{Dressed state formalism}\label{sec:dressed}
\subsection{Conserved occupations in dressed states}\label{sec:dressed-states}
We start from a clean system in a uniform, time-dependent electric field $\bE(t)=-\partial_t\mathbf A(t)$, in which Bloch electrons with charge $-e$ experience the minimal-coupling velocity-gauge Hamiltonian $H(\bq+e\mathbf A(t))$ at canonical momentum $\bq$; hereafter we set $e=\hbar=1$. Translational symmetry keeps different $\bq$ from mixing, so each $\rho_\bq$ evolves unitarily as $\rho_\bq(t) = U_\bq \rho(-\infty)U_\bq^\dagger$ with $U_\bq=\mathcal Te^{-i\int_{-\infty}^{t}H(\bq+\mathbf A(t'))\,dt'}$. We can define the initial state as $\rho_\bq(-\infty)=\sum_nf_{n\bq}P_{n\bq}$, with $f_{n\bq}$ the initial occupation of the initial state $P_{n\bq}=\vert u_{n\bq}\rangle\langle u_{n\bq}\vert$. The unitary evolution can act only on the state part and the occupations stay conserved as~\cite{vonneumann1996mathematische,houston1940acceleration,krieger1986time},
\begin{equation}
\rho(t)=\sum_{n\bq}f_{n\bq}\,\tilde P_{n\bq}(t),\quad \tilde P_{n\bq}=U_\bq P_{n\bq}U_\bq^\dagger .
\label{eq:rho}
\end{equation}
Conventional density matrix formalism writes $\rho(t)$ in the unperturbed basis $P_{n\bq}$, which leads to unconserved occupation and interband coherences [Fig.~\ref{fig:basis}(a)]. Equation~\eqref{eq:rho} instead expands $\rho_\bq(t)$ in a field dressed state basis $\tilde P_{n\bq}$~\cite{jones1934general,houston1940acceleration,krieger1986time} that keeps its occupation $f_{n\bq}$ [Fig.~\ref{fig:basis}(c)]. Since this holds for any initial occupation, not only an equilibrium one, the formalism and the periodic table below also apply far from equilibrium.

\begin{figure*}[t]
\centering
\includegraphics[width=\textwidth]{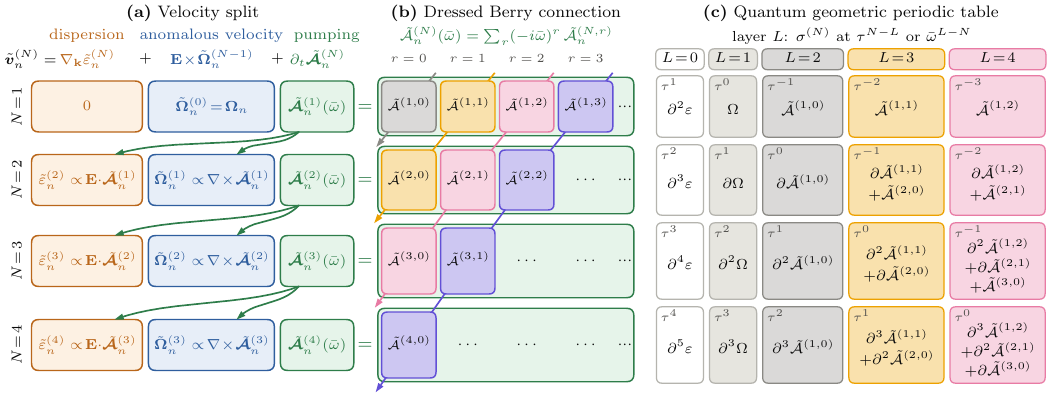}%
\vspace{-4pt}
\caption{(a) Recursion of the three blocks of Eq.~\eqref{eq:split}, rows $N=1$--$4$: the dressed Berry connection $\ctilde{\mathcal A}^{(N)}_n(\bar\omega)$ determines the Thouless pumping of order $N$ and the dispersion and anomalous-velocity blocks of order $N+1$ [Eq.~\eqref{eq:work}]. (b) A further frequency (lifetime) expansion of the dressed Berry connection, with blocks of same color by same $N+r$. The arrows give the order in which the cells enter each layer, the \emph{quantum geometric Madelung rule} (Sec.~\ref{sec:layers}). (c) The \emph{quantum geometric periodic table}: the layer $L$ of $\sigma^{(N)}$, at $\tau^{N-L}$, uses only the colored cells with $N+r=L-1$ [Eq.~\eqref{eq:count}]. Online version~\cite{qgptsite}.}
\label{fig:recursion}
\end{figure*}

In an equivalent length gauge~\cite{ventura2017gauge,taghizadeh2017linear,passos2018nonlinear} (Supplemental Material (SM)~\cite{supp} Sec.~S1), Eq.~\eqref{eq:rho} reads $\rho(\bk,t)=\sum_{n\bk}f_n(\bk-\mathbf A(t))\,\tilde P_n(\bk,t)$, with $f_n(\bk)$ the initial occupation of band $n$ at momentum $\bk$. The occupation only shifts with the field [Fig.~\ref{fig:basis}(c)], while the dressed band in length gauge obeys:
\begin{equation}
\partial_t\tilde P_n=-i[H(\bk),\tilde P_n]+\bE(t)\cdot\nabla_\bk\tilde P_n .
\label{eq:eom}
\end{equation}
As in semiclassics, $f_n(\bk-\mathbf A(t))$ solves the Boltzmann equation $\partial_tf_n=\bE\cdot\nabla_\bk f_n$, and $\tilde P_n$ takes the place of the wave packet [Fig.~\ref{fig:basis}(b)]. 
However, the semiclassics assumes the field must be weak and slow on the scale of the gap~\cite{sundaram1999wave,xiao2010berry}.
Yet our dressed formalism Eq.~\eqref{eq:rho} is exact for any uniform $\bE(t)$, of any frequency and magnitude.

\subsection{Recursive solution of dressed states}\label{sec:recursion}

For simplicity we drop the arguments $\bk$ and $t$. Let $H\vert u_n\rangle=\varepsilon_n\vert u_n\rangle$ with the band projector $P_n=\vert u_n\rangle\langle u_n\vert$. For a monochromatic perturbation $\bE e^{-i\bar\omega t}$, $\bar\omega=\omega+i\eta$ with switching rate $\eta$, Eq.~\eqref{eq:eom} can be solved order by order in the field with $\tilde P_n=\sum_{N\ge0}P^{(N)}_ne^{-iN\bar\omega t}$ and $P^{(0)}_n=P_n$: 
\begin{equation}
\bigl(P^{(N)}_n\bigr)_{ml}=\begin{cases}\dfrac{i\bigl(\bE\cdot\nabla_\bk P^{(N-1)}_n\bigr)_{ml}}{N\bar\omega-\varepsilon_{ml}},& m\neq l,\\[6pt]
\mp\sum_{j=1}^{N-1}\bigl(P^{(j)}_nP^{(N-j)}_n\bigr)_{ll},& m=l,\end{cases}
\label{eq:rec}
\end{equation}
with $\varepsilon_{ml}=\varepsilon_m-\varepsilon_l$ and the upper (lower) sign for $l=n$ ($l\neq n$). Each $P^{(N)}_n$ is fixed by the lower orders (orders $0,1,\dots,N-1$) alone (SM Sec.~S1). 
Built from projectors only, every term is gauge invariant and easily generalizable to degenerate bands~\cite{graf2021berry,ahn2022riemannian,avdoshkin2023extrinsic,mitscherling2025gauge,ma2010abelian}. 
For a perturbation with several frequencies, $N\bar\omega$ is replaced by the sum of the absorbed frequencies.

\subsection{Dressed velocity and dressed Berry connection}\label{sec:velocity}

The charge current is $\mathbf j=-e\sum_n\int_\bk f_n(\bk-\mathbf A)\,\tilde{\bm v}_n$, occupation times velocity as in semiclassics, with the dressed velocity $\tilde{\bm v}_n=\Tr[\tilde P_n\nabla_\bk H]$. For any projector solving Eq.~\eqref{eq:eom} it splits exactly into three parts (SM Sec.~S2),
\begin{equation}
\tilde{\bm v}_n=\nabla_\bk\tilde\varepsilon_n+\bE\times\tilde{\bm\Omega}_n+\partial_t\ctilde{\bm{\mathcal A}}_n,
\label{eq:split}
\end{equation}
with the dressed dispersion $\tilde\varepsilon_n=\Tr[\tilde P_nH]$ and dressed Berry curvature $\tilde\Omega^{ab}_n=\epsilon^{abc}\tilde{\bm\Omega}_n^c=i\Tr(\tilde P_n[\partial_a\tilde P_n,\partial_b\tilde P_n])$. The first two correspond to the band (group) velocity and the anomalous velocity of semiclassics. The third is the velocity of Thouless pumping~\cite{thouless1983quantization,sundaram1999wave,xiao2010berry}, which is usually neglected in semiclassics. It is the Berry curvature in the $(t,\bk)$ plane, $\partial_t\ctilde{\bm{\mathcal A}}_n=i\Tr(\tilde P_n[\partial_t\tilde P_n,\nabla_\bk\tilde P_n])$ and its time integral, added to the gauge-dependent unperturbed intraband Berry connection $\bm\xi_n=i\langle u_n|\nabla_\bk u_n\rangle$, defines the dressed Berry connection 
\begin{equation}
\ctilde{\bm{\mathcal A}}_n\equiv i\langle\tilde u_n|\nabla_\bk\tilde u_n\rangle,
\end{equation}
with $\tilde P_n=|\tilde u_n\rangle\langle\tilde u_n|$ in the gauge $\langle\tilde u_n|\partial_t\tilde u_n\rangle=0$ (see SM Sec.~S2); the added part is the gauge invariant positional shift of the dressed state, whose first- and second-order static parts correspond to the positional shifts in Refs.~\cite{gao2014field,xiang2022third}. The three velocities are not independent: for any $\bE(t)$ the dressed Berry connection determines the dispersion and the curvature,
\begin{equation}
\partial_t\tilde\varepsilon_n=-\bE(t)\cdot\partial_t\ctilde{\bm{\mathcal A}}_n,\qquad \tilde{\bm\Omega}_n=\nabla_\bk\times\ctilde{\bm{\mathcal A}}_n .
\label{eq:work}
\end{equation}
The dressed energy changes by the work of the field on the pumping current, and the curvature is the curl of the dressed Berry connection (proof see SM Sec.~S2). 

Therefore, solving for the dressed Berry connection from the dressed state determines every order of conductivity and leads to the quantum geometric periodic table. 
\subsection{Expansion in the field and the frequency}\label{sec:expansion}

For the perturbation $\bE e^{-i\bar\omega t}$, every dressed quantity can be expanded in order of the field: $X_n=\sum_{N\ge0}X^{(N)}_ne^{-iN\bar\omega t}$ for $X=\tilde\varepsilon,\tilde{\bm\Omega},\ctilde{\bm{\mathcal A}},\tilde{\bm v}$, with $X^{(N)}_n \propto \bE^N$. The velocity of order $N$ is 
\begin{equation}
 \tilde{\bm v}^{(N)}_n=\nabla_\bk\tilde\varepsilon^{(N)}_n+\bE\times\tilde{\bm\Omega}^{(N-1)}_n-iN\bar\omega\,\ctilde{\bm{\mathcal A}}^{(N)}_n  
\end{equation}
with $\tilde\varepsilon^{(N)}_n=-\tfrac{N-1}{N}\,\bE\cdot\ctilde{\bm{\mathcal A}}^{(N-1)}_n,\,\tilde{\bm\Omega}^{(N-1)}_n=\nabla_\bk\times\ctilde{\bm{\mathcal A}}^{(N-1)}_n$ from Eq.~\eqref{eq:work}.
Therefore, the pumping velocity and the dressed Berry connection are not just corrections to semiclassics but the generator of the periodic table [Fig.~\ref{fig:recursion}(a)]. Each harmonic of the dressed Berry connection follows from those of the dressed projector:
$\ctilde{\bm{\mathcal A}}^{(N)}_n=\frac{i}{N}\sum_{p+j+q=N}j\,\Tr\bigl(P^{(p)}_n[P^{(j)}_n,\nabla_\bk P^{(q)}_n]\bigr)$.

In dc transport ($\omega=0$) an adiabatically switched-on field is usually used to introduce a phenomenological lifetime $\tau$, i.e., $\bar\omega=i/\tau$, so expansions in powers of $\bar\omega$ determine the expansion in $\tau$. Away from optical frequencies, $N\omega\ll\lvert\varepsilon_{ml}\rvert$, both projectors [Eq.~\eqref{eq:rec}] and velocities [Eq.~\eqref{eq:split}] are regular in $\bar\omega$. We therefore expand $X^{(N)}_n=\sum_{r\ge0}(-i\bar\omega)^rX^{(N,r)}_n$, where in dc transport the superscript $(N,r)$ labels the order $E^N\tau^{-r}$ [Fig.~\ref{fig:recursion}(b)].
The dressed states and velocity thus contribute only $\tau^{-r}$ with $r\ge0$, and every positive power of $\tau$ comes from the shifted occupation $f_n(\bk-\mathbf A)$, with $\mathbf A\propto1/\bar\omega\propto\tau$, which helps build the periodic table [Fig.~\ref{fig:recursion}(c)].

We note our dressed state formalism holds for any complex $\bar\omega$ including optical frequencies, where the denominators in Eq.~\eqref{eq:rec} become resonant and give the injection and shift currents~\cite{sipe2000second,morimoto2016topological,dejuan2017quantized,ahn2020low,ahn2022riemannian} (SM Sec.~S4).

\begin{table*}[!t]
\caption{Quantum geometry of the first few cells $\ctilde{\mathcal A}^{(N,r)}_{a;b\cdots}$ (left) and their building blocks (right), all for band $n$, whose index we drop for simplicity; only off-diagonal elements are band\mbox{-}normalized. Parentheses around indices denote the average over all orderings of the enclosed indices, e.g.\ $X_{(abc)}=\tfrac16(X_{abc}+X_{acb}+X_{bac}+X_{bca}+X_{cab}+X_{cba})$. $(XYZ)_{nn} \equiv \sum_{m,l} X_{nm} Y_{ml} Z_{ln}$.}
\label{tab:cells}
\centering
\footnotesize
\renewcommand{\arraystretch}{1.4}
\begin{tabular}{@{}l@{\hspace{6pt}}l@{\hspace{12pt}}l@{\hspace{6pt}}l@{\hspace{10pt}}l@{}}
\hline\hline
$(N,r)$ & $\ctilde{\mathcal A}^{(N,r)}_{a;b\cdots}$ & symbol & definition & name\\[2pt]
\hline
\smash{\raisebox{-7.75pt}{$(1,r)$}} & \smash{\raisebox{-7.75pt}{$2\mathrm{Re}\bigl[(-i)^r\mathcal Q^{(r+1)}_{ab}\bigr]\propto\begin{cases}g^{(r+1)}_{ab}, & r\ \text{even}\\ \Omega^{(r+1)}_{ab}, & r\ \text{odd}\end{cases}$}} & $\mathcal A^a_{mn}$, $\xi^a_m$ & $i\langle u_m|\partial_au_n\rangle$, $i\langle u_m|\partial_au_m\rangle$ & interband, intraband Berry connection\\[2pt]
 &  & $(X)_{mn;c}$ & $(\partial_c-i\xi^c_m+i\xi^c_n)X_{mn}$ & covariant derivative\\[2pt]
$(2,0)$ & $3\bigl[\mathcal C''^{(1)}-\mathcal L'^{(1)}\bigr]_{(abc)}+\tfrac12\partial_c\Omega^{(2)}_{ab}$ & $\overline{X}_{mn}$, $(\overline{X}_{(r)})_{mn}$ & $X_{mn}/\varepsilon_{mn}$, \ $X_{mn}/\varepsilon^r_{mn}$ & band normalization (b.-n.)\\[2pt]
$(2,1)$ & $-6\bigl[\mathcal C'^{(2)}_{abc}-\mathcal C'^{(2)}_{(abc)}\bigr]+3\,\partial^{\vphantom{(3)}}_{(a}g^{(3)}_{bc)}$ & $\mathcal Q^{(r)}_{ab}=g-\tfrac i2\Omega$ & $\bigl(\overline{\mathcal A}{}^a_{(r)}\mathcal A^b\bigr)_{nn}$ & (b.-n.)\ quantum geometric tensor\\[2pt]
 & $-6\bigl[\mathcal L''^{(2)}_{abc}-\mathcal L''^{(2)}_{(abc)}\bigr]$ & $\mathcal C^{(r)}_{abc}=\mathcal C'+i\mathcal C''$ & $\bigl(\overline{\mathcal A}{}^a_{(r)}\,(\overline{\mathcal A}{}^b)_{;c}\bigr)_{nn}$ & (b.-n.)\ quantum connection\\[2pt]
$(3,0)$ & $-\frac43\,\partial_a\mathcal C'^{(2)}_{bcd}-8\mathcal C''^{(1)}_{(abc;d)}$ & $\mathcal C^{(r)}_{abc;d}=\mathcal C'+i\mathcal C''$ & $\bigl(\overline{\mathcal A}{}^a_{(r)}\mathcal A^b\,\overline{(\overline{\mathcal A}{}^c)_{;d}}\bigr)_{nn}$ & (b.-n.)\ 3-band quantum connection\\[2pt]
 & $-2\bigl[\mathcal D'^{(1)}_{ab;cd}+\mathcal D'^{(1)}_{bc;da}\bigr]$ & $\mathcal D^{(r)}_{ab;cd}=\mathcal D'+i\mathcal D''$ & $\bigl(\overline{\mathcal A}{}^a_{(r)}\,\bigl(\overline{(\overline{\mathcal A}{}^b)_{;c}}\bigr)_{;d}\bigr)_{nn}$ & (b.-n.)\ 2nd-order quantum connection\\[2pt]
 & $+\frac23\,\partial_a\mathcal L''^{(2)}_{bcd}+2\,\partial_d\mathcal L''^{(2)}_{abc}$ & $\mathcal L^{(r)}_{abc}=\mathcal L'+i\mathcal L''$ & $\bigl(\overline{\mathcal A}{}^a_{(r)}\mathcal A^b\,\overline{\mathcal A}{}^c\bigr)_{nn}$ & (b.-n.)\ 3-band loop\\[2pt]
 & $-4g^{(2)}_{(ab}g^{(1)}_{cd)}+4\mathcal L'^{(1)}_{(abcd)}$ & $\mathcal L^{(r)}_{abcd}=\mathcal L'+i\mathcal L''$ & $\bigl(\overline{\mathcal A}{}^a_{(r)}\mathcal A^b\,\overline{\mathcal A^c\,\overline{\mathcal A}{}^d}\bigr)_{nn}$ & (b.-n.)\ 4-band loop\\[2pt]
\hline\hline
\end{tabular}
\end{table*}
\section{\texorpdfstring{\hspace*{-7pt}\mbox{Quantum geometric periodic table}}{Quantum geometric periodic table}}\label{sec:hierarchy}
\subsection{Layers of the conductivity}\label{sec:layers}
In this section we expand the $N$-th order conductivity $\sigma^{(N)}_{a;b_1\cdots b_N}$, defined by $j^{(N)}_a=\sigma^{(N)}_{a;b_1\cdots b_N}E_{b_1}\cdots E_{b_N}$, as $\sigma^{(N)}=\sum_r\tau^{-r}\sigma^{(N,r)}$ and define the layer $L$ as its $\tau^{N-L}$ part. We will show that the same $L$-th layers consist of the same geometric quantities as shown in Fig.~\ref{fig:recursion}(c).

The current pairs the occupation, $f_n(\bk-\mathbf A)=\sum_N\frac1{N!}\bigl(\frac{i}{\bar\omega}\bigr)^N(\bE\cdot\nabla_\bk)^Nf_n\,e^{-iN\bar\omega t}$, with the dressed velocity. In transport $i/\bar\omega=\tau$, each $\bE\cdot\nabla_\bk$ acting on $f_n$ brings one positive power of $\tau$. 
Integrating by parts moves the derivatives from the occupation onto the velocity. Since the three velocities in Eq.~\eqref{eq:split} all come from the dressed Berry connection by Eq.~\eqref{eq:work}, counting the derivatives then gives, with $\avg{X}\equiv-e\sum_n\int_\bk f_nX_n$, the layer $L$ of $\sigma^{(N)}$ at $\tau^{N-L}$,
\begin{equation}
\sigma^{(N)}_{a;b_1\cdots b_N}\big\rvert_{\tau^{N-L}}\propto\sum_{N'+r'=L-1}^{N-N'\ge0}\avg{\partial^{N-N'}\ctilde{\mathcal A}^{(N',r')}_{a;b_1\cdots b_{N'}}},
\label{eq:count}
\end{equation}\ignorespaces
 up to permutations of $a,b_1,\dots,b_N$, where the derivatives carry the remaining $N-N'$ indices and the dressed Berry connection polarizability is defined by
\begin{equation}
\ctilde{\mathcal A}^{(N,r)}_{n,a}=\ctilde{\mathcal A}^{(N,r)}_{n,a;b_1\cdots b_N}E_{b_1}\cdots E_{b_N}.\label{eq:polarizability}
\end{equation}\ignorespaces
Here $\ctilde{\mathcal A}^{(N',r')}_n$ comes from the frequency expansion $\ctilde{\mathcal A}^{(N')}_n=\sum_{r'\ge0}(-i\bar\omega)^{r'}\ctilde{\mathcal A}^{(N',r')}_n$ and we omit the numerical coefficients (detailed in SM Sec.~S7). Each layer thus uses the cells of a single anti-diagonal of Fig.~\ref{fig:recursion}(b), color $N'+r'=L-1$, each with $N-N'$ derivatives [Fig.~\ref{fig:recursion}(c)]. Going from $N$ to $N+1$ in the same layer, every cell gains one derivative, i.e., one more dipole, and at most one new cell enters. The only contributions not fixed by $\ctilde{\bm{\mathcal A}}$ are the unperturbed dispersion and Berry curvature, which supply the first two layers, i.e., $L=0,1$ in Fig.~\ref{fig:recursion}(c).

Ordered by $N$ in rows and by $L$ in columns [Fig.~\ref{fig:recursion}(c)], these layers form the \emph{\mbox{quantum geometric periodic table}}: like the groups of elements, each column shares the same geometric quantities, namely the Drude terms $\partial^{N+1}\varepsilon$ ($L=0$), the Berry-curvature multipoles $\partial^{N-1}\Omega$ ($L=1$), and, in the layers $L\ge2$, the multipoles of the dressed Berry connection polarizability $\ctilde{\mathcal A}^{(N',r')}_{n,a;b_1\cdots b_{N'}}$. The table is filled by the \emph{\mbox{quantum geometric Madelung rule}}: layer $L$ holds only the cells with $N'+r'=L-1$, which enter one by one from $N'=1$ as $N$ grows, along the arrows in Fig.~\ref{fig:recursion}(b), just as atomic subshells of equal $n+l$ fill in order of $n$, but here without exceptions.

\subsection{Dressed Berry connection cells}\label{sec:cells}

Table~\ref{tab:cells} lists the dressed Berry connection polarizabilities and their corresponding quantum geometric quantities needed to fill the periodic table in Fig.~\ref{fig:recursion}(c) (derivation in SM Sec.~S3). 

Every quantity in Table~\ref{tab:cells} is the diagonal element $(\cdots)_{nn}$ of a matrix product of three building blocks: the interband Berry connection $\mathcal A^a_{m\neq n}$, its covariant derivatives, and their band normalizations. Viewed as operators, $\hat X=\sum_{m\neq n}\lvert u_m\rangle X_{mn}\langle u_n\rvert$ with, e.g., $X=\mathcal A^a$, $\overline{\mathcal A}{}^a$ or $(\mathcal A^b)_{;c}$, these blocks and their products are gauge invariant, and so is every geometric quantity in Table~\ref{tab:cells}.

The first row is built from the band-normalized quantum geometric tensor $\mathcal Q^{(r)}_{ab}=\sum_{m\neq n}\mathcal A^a_{nm}\mathcal A^b_{mn}/\varepsilon_{nm}^r=g^{(r)}_{ab}-\frac{i}{2}\Omega^{(r)}_{ab}$, whose symmetric real part $g^{(r)}$ and antisymmetric imaginary part $\Omega^{(r)}$ are the band-normalized quantum metric and Berry curvature (the usual ones at $r=0$). The cells $\ctilde{\mathcal A}^{(1,r)}$ alternate between the two: $\ctilde{\mathcal A}^{(1,0)}$, $\ctilde{\mathcal A}^{(1,1)}$, $\ctilde{\mathcal A}^{(1,2)}$, $\ctilde{\mathcal A}^{(1,3)}$ are built from $g^{(1)}$, $\Omega^{(2)}$, $g^{(3)}$, $\Omega^{(4)}$, i.e.,\ from $g^{(r+1)}$ for even $r$ and $\Omega^{(r+1)}$ for odd $r$. The linear static dressed Berry connection $\ctilde{\mathcal A}^{(1,0)}_a=G_{ab}E_b=2g^{(1)}_{ab}E_b$ is the positional shift, whose Thouless pumping gives the quantum geometric capacitance at linear order~\cite{komissarov2024quantum}; one derivative of $G$, the band normalized quantum-metric dipole, enters the intrinsic 2nd order conductivity~\cite{gao2014field}. The 2nd order static dressed Berry connection is $\ctilde{\mathcal A}^{(2,0)}_a = (T_{abc}+\tfrac12\partial_c\Omega^{(2)}_{ab})E_bE_c$, whose fully symmetric part $T_{abc}=3[\mathcal C''^{(1)}-\mathcal L'^{(1)}]_{(abc)}$ is the tensor of the third-order intrinsic Hall effect~\cite{xiang2022third}; its dipole together with $\partial^2\ctilde{\mathcal A}^{(1,1)}$ gives the intrinsic third-order conductivity obtained in Ref.~\cite{mandal2024quantum}.

From the periodic table, we find every layer at a non-negative power of $\tau$ is a Fermi-surface term, except the linear order anomalous Hall conductivity; the Fermi sea enters only at negative powers of $\tau$ as the polarization current of insulators~\cite{kingsmith1993theory,resta1994macroscopic}, which in the clean limit oscillates at frequency $\omega$ and contributes to the quantum capacitance~\cite{komissarov2024quantum}. 

\section{Cross-formalism checks}\label{sec:cross}
The dressed state formalism not only gives the periodic table in density matrix formalism with lifetime introduced through an adiabatic switching rate, but also provides a unified framework for other formalisms that introduce the relaxation differently. With each relaxation approximation implemented, our dressed state formalism reproduces the reported results from other formalisms, and Table~\ref{tab:tau0} classifies the disputes over the intrinsic second-order conductivity by the velocities of Eq.~\eqref{eq:split} that contribute and the quasi-equilibrium relaxed toward in Eq.~\eqref{eq:nest}.

\subsection{Fermionic bath and Green's functions}\label{sec:bath}

We start with the Green's function formalism, which introduces the lifetime through the self-energy~\cite{du2021quantum,michishita2021effects,michishita2022dissipation}. A frequently used model couples the system to a wide-band fermionic bath, which gives every band the same self-energy $\Sigma^R=-i\Gamma\equiv-i/2\tau$ (R represents retarded). Tracing out the bath~\cite{kitamura2026quantum} gives, off resonance, an effective Liouvillian equation whose solution is exact up to $\mathcal{O}(\Gamma)$ (SM Sec.~S5),
\begin{equation}
\partial_t\rho=-i[H(\bk),\rho]+\bE\cdot\nabla_\bk\rho-\frac{\rho-\sum_nf^{\rm q.e.}_n\tilde P_n}{\tau}.
\label{eq:bath}
\end{equation}
The first two terms are the clean evolution of Eq.~\eqref{eq:eom}; the last relaxes $\rho$ at the rate $1/\tau$ toward the quasi-equilibrium state $\sum_nf^{\rm q.e.}_n\tilde P_n$ on the same dressed bands. With the lifetime now set by the bath, we put $\bar\omega=0$. Here the occupation $f^{\rm q.e.}_n$ averages the reservoir distribution $f(\varepsilon)$ over the energy spectrum $\tilde{\mathsf A}_n$ of the dressed state,
\begin{equation}
\begin{split}
f^{\rm q.e.}_n&=\int\frac{d\varepsilon}{2\pi}f(\varepsilon)\tilde{\mathsf A}_n(\varepsilon),\\
\tilde{\mathsf A}_n(\varepsilon)&=\int d\xi\,e^{-i\varepsilon\xi}\langle\tilde u_n(\xi/2)\vert\tilde u_n(-\xi/2)\rangle,
\end{split}\label{eq:fqe}
\end{equation}
where $\vert\tilde u_n(t)\rangle=U_\bk(t)\vert u_{n\bk}\rangle$ keeps its dynamical phase, unlike the gauge $\langle\tilde u_n\vert\partial_t\tilde u_n\rangle=0$ used for the dressed Berry connection. When $\bE = 0$, $\langle\tilde u_n(\xi/2)\vert\tilde u_n(-\xi/2)\rangle=e^{i\varepsilon_n\xi}$ and $\mathsf A_{0,n}(\varepsilon) = 2\pi \delta(\varepsilon - \varepsilon_n)$ is just the energy spectrum of the unperturbed state, which makes $f^{\rm q.e.}_n = f_n^{(0)}{}\equiv f(\varepsilon_n)$ just equilibrium. However, when $\bE \neq 0$, the $f^{\rm q.e.}_n$ will deviate from equilibrium $f_n^{(0)}$ toward a quasi-equilibrium occupation.

\begin{table*}[t]
\caption{Intrinsic second-order conductivity $\sigma^{(2,0)}_{a;bc}$ in different formalisms. An entry $X$ stands for $\avg{X}\equiv-e\sum_n\int_\bk f_nX_n$, with $f'$ or $f''$ in place of $f_n$ where written, and the band index $n$ is omitted where not shown. Here $G_{bc}=2g^{(1)}_{bc}$, $g_{bc}=g^{(0)}_{bc}$, $\partial_{(b}G_{c)a}=\tfrac12(\partial_bG_{ca}+\partial_cG_{ba})$ and $\Delta^a_{mn}=\partial_a\varepsilon_m-\partial_a\varepsilon_n$. In the semiclassical rows, references marked $\uparrow$ ($\downarrow$) take the upper (lower) signs. Some references print coefficients that differ from this table; see SM Sec.~S8.}
\label{tab:tau0}
\begin{ruledtabular}
\footnotesize
\setlength{\tabcolsep}{3pt}
\renewcommand{\arraystretch}{1.3}
\begin{tabular}{llcccl}
\multicolumn{2}{c}{Formalism} & $\nabla_\bk\tilde\varepsilon$ & $\bE\times\tilde{\bm\Omega}$ & $\partial_t\ctilde{\bm{\mathcal A}}$ & \multicolumn{1}{c}{$\delta f$}\\
\colrule
\textit{Green's function} & fermion bath~\cite{kitamura2026quantum,guo2026dissipation,ulrich2026quantum,shibata2026second} & $-\tfrac12\partial_aG_{bc}$ & $\partial_aG_{bc}-\partial_{(b}G_{c)a}$ & $0$ & $\tfrac12\partial_aG_{bc}-\tfrac12f'\partial_ag_{bc}+\tfrac1{24}f''\partial_a\partial_b\partial_c\varepsilon_n$\\
 & $\omega_{1,2}\to\omega_{1,2}+i\eta$~\cite{kaplan2023unifying,zhang2026nonlinear} & $-\tfrac12\partial_aG_{bc}$ & $\partial_aG_{bc}-\partial_{(b}G_{c)a}$ & $-\partial_{(b}G_{c)a}$ & $0$\\
\textit{Semiclassical} & $f_0(\tilde\varepsilon)$~[\citenum{xiao2025proper}$^{\uparrow}$, \citenum{tang2026absence}$^{\uparrow}$, \citenum{wei2026intrinsic}$^{\uparrow}$, \citenum{qiang2026clarification}$^{\downarrow}$] & $\mp\tfrac12\partial_aG_{bc}$ & $\partial_aG_{bc}-\partial_{(b}G_{c)a}$ & $0$ & \llap{$\pm$}$\tfrac12\partial_aG_{bc}$\\
 & bare $f_0$~[\citenum{jia2024equivalence}$^{\uparrow}$, \citenum{farrag2026high}$^{\downarrow}$, \citenum{kaplan2024unification}$^{\downarrow}$] & $\mp\tfrac12\partial_aG_{bc}$ & $\partial_aG_{bc}-\partial_{(b}G_{c)a}$ & $0$ & $0$\\
 & bare $f_0$, no $\nabla_\bk\tilde\varepsilon$~\cite{gao2014field,wang2021intrinsic,liu2021intrinsic} & $0$ & $\partial_aG_{bc}-\partial_{(b}G_{c)a}$ & $0$ & $0$\\
\textit{Density matrix} & adiabatic~\cite{das2023intrinsic,ahmad2026length,wang2024intrinsic} & $-\tfrac12\partial_aG_{bc}$ & $\partial_aG_{bc}-\partial_{(b}G_{c)a}$ & $-\partial_{(b}G_{c)a}$ & $0$\\
 & RTA to $\rho_0$~\cite{terada2025problem} & $-\tfrac12\partial_aG_{bc}$ & $\partial_aG_{bc}-\partial_{(b}G_{c)a}$ & $0$ & $\sum_{m\neq n}\Delta^a_{mn}\,g^{bc}_{nm}/\varepsilon_{nm}^2$ (Fermi sea)\\
\end{tabular}
\end{ruledtabular}
\end{table*}
The solution of Eq.~\eqref{eq:bath} keeps the form $\rho=\sum_nf_n\tilde P_n$, but the occupation no longer only drifts as $f^{(0)}_n(\bk-\mathbf A)$: it relaxes toward the quasi-equilibrium occupation,
\begin{equation}
(\partial_t-\bE\cdot\nabla_\bk)f_n=-\frac{f_n-f^{\rm q.e.}_n}{\tau}.
\label{eq:fbath}
\end{equation}
At dc its steady state is the series $f_n=\sum_N\tau^N(\bE\cdot\nabla_\bk)^Nf^{\rm q.e.}_n$. As in adiabatic switching, integrating by parts moves every $\bE\cdot\nabla_\bk$ onto the dressed velocity.
Since $\bar\omega=0$, the pumping $\partial_t\ctilde{\bm{\mathcal A}}_n\propto iN\bar\omega$ drops out and only the static ($r=0$) cells of Fig.~\ref{fig:recursion} enter, which gives the periodic table for relaxation toward a quasi-equilibrium,
\begin{equation}
\begin{aligned}
\sigma^{(N)}\big\rvert_{\tau^{N-L}}\propto{}&\avg{\partial^{N-L+1}\varepsilon}_L\\
&+\sum_{N'+j=L-1}\avg{\partial^{N-L+1}\ctilde{\mathcal A}^{(N',0)}}_j.
\end{aligned}
\label{eq:countbath}
\end{equation}
Compared with Eq.~\eqref{eq:count}, the average over the equilibrium occupation is replaced by that over the quasi-equilibrium one, $f^{\rm q.e.}_n=f^{(0)}_n+\sum_{j\ge1}\delta f^{(j)}_n$, with the unperturbed equilibrium $f^{(0)}_n=f(\varepsilon_n)$ and shifted quasi-equilibrium $\delta f^{(j)}_n\propto \bE^j$; $\avg{X}_0=-e\sum_n\int_\bk f^{(0)}_nX_n$ and $\avg{X}_{j\ge1}=-e\sum_n\int_\bk\delta f^{(j)}_nX_n$ average over the unperturbed equilibrium and the order-$\bE^j$ part of the shifted quasi-equilibrium. 
Equation~\eqref{eq:countbath} holds for order-$\tau^{\geq0}$ terms, and $\tau^{<0}$ terms are at order $\mathcal{O}(\tau^{-1})$ (SM Sec.~S5).  We note that Eq.~\eqref{eq:bath} extends the dc, second-order result of Ref.~\cite{kitamura2026quantum} to any off-resonant frequency and every order in $\bE$.

Another Green's function approach introduces the lifetime by the analytic continuation $\omega_{1,2}\to\omega_{1,2}+i\eta$ of the clean-limit response~\cite{kaplan2023unifying,zhang2026nonlinear}. Although formulated in the velocity gauge, this is adiabatic switching and reproduces our length-gauge dressed-state results of Secs.~\ref{sec:dressed} and~\ref{sec:hierarchy}.

\subsection{Semiclassical theories and the shifted quasi-equilibrium}\label{sec:semiclassics}

Semiclassics works in the dc or low-frequency limit and keeps the same static dressed velocities $\nabla_\bk\tilde\varepsilon_n+\bE\times\tilde{\bm\Omega}_n$ without Thouless pumping. Its occupation obeys a Boltzmann equation with phenomenological relaxation the same as in Eq.~\eqref{eq:fbath}, where $f^{\rm q.e.}_n$ is replaced by $f(\varepsilon_n)$~\cite{gao2014field,jia2024equivalence,kaplan2024unification,farrag2026high} or by $f(\tilde\varepsilon_n)$~\cite{xiao2025proper,tang2026absence}, depending on whether one chooses an unperturbed or a dressed energy to relax toward. We note that both choices are contained in the quasi-equilibrium computed in the Green's function formalism, which can be summarized by
\begin{equation}
\underbrace{f^{\rm q.e.}_n}_{\text{bath}} = \underbrace{\overbrace{f(\varepsilon_n)}^{\text{bare }f_0}+\delta f^{\varepsilon}_n}_{f_0(\tilde\varepsilon)}+\,\delta f^{\rm geo}_n.
\label{eq:nest}
\end{equation}
Here we define $\delta f^{\varepsilon}_n=f(\tilde\varepsilon_n)-f(\varepsilon_n)$ as the shifted quasi-equilibrium caused only by the dressed dispersion, and the geometric part $\delta f^{\rm geo}_n=f^{\rm q.e.}_n-f(\tilde\varepsilon_n)$. The three choices of the shifted quasi-equilibrium are contained in one another, at every order in $\bE$ and for the coefficients of $\tau^{p\ge0}$.

Both $\delta f^{\varepsilon}$ and $\delta f^{\rm geo}$ start at $\bE^2$, so the first differences between the formalisms appear at $N=2$, $\tau^0$, i.e.,\ in the disputed intrinsic second-order conductivity. At $\mathcal{O}(\bE^2)$,
\begin{equation}
\begin{aligned}
\delta f^{\varepsilon}_n&=-\tfrac12f'(\varepsilon_n)G^{bc}_nE_bE_c,\\
\delta f^{\rm geo}_n&=\tfrac12f''(\varepsilon_n) g^{bc}_nE_bE_c-\tfrac1{24}f'''(\varepsilon_n) (\bE\cdot\nabla_\bk)^2\varepsilon_n .
\end{aligned}
\label{eq:df2}
\end{equation}

Because $f(\tilde\varepsilon_n)\partial_a\tilde\varepsilon_n$ is a total derivative, the shift $\delta f^{\varepsilon}$ caused by the dressed dispersion cancels the $\partial_a\tilde\varepsilon_n$ part of the dressed velocity in the $\tau^0$ layer at every order in $\bE$. This makes the $\tau^0$ current computed from a semiclassical relaxation toward $f_0(\tilde\varepsilon)$ purely transverse~\cite{qiang2026clarification}, while the geometric shift $\delta f^{\rm geo}_n$ further contributes a longitudinal component~\cite{kitamura2026quantum,guo2026dissipation,ulrich2026quantum,shibata2026second,michishita2022dissipation}.

We further note that in some semiclassical approaches~\cite{fang2024quantum,qiang2026clarification,farrag2026high}, dressed dispersions up to second order are treated as $\Tr[\tilde P_n(H+e\bE\cdot\hat{\mathbf r})]=\tilde\varepsilon_n+e\bE\cdot\ctilde{\bm{\mathcal A}}_n$, i.e., $\varepsilon_n+\tfrac12G^{bc}_nE_bE_c$ once the gauge-dependent $e\bE\cdot\bm\xi_n$ is dropped, instead of $\tilde\varepsilon_n=\Tr[\tilde P_nH]=\varepsilon_n-\tfrac12G^{bc}_nE_bE_c$~\cite{jia2024equivalence}. This overcounts the field-induced dipole energy $e\bE\cdot\ctilde{\bm{\mathcal A}}^{(1,0)}_n=G^{bc}_nE_bE_c$: in the length gauge the velocity operator is $\hat{\bm v}=d\hat{\mathbf r}/dt=i[H+e\bE\cdot\hat{\mathbf r},\hat{\mathbf r}]=\nabla_\bk H$, since $[\hat{\mathbf r},e\bE\cdot\hat{\mathbf r}]=0$, so the dipole energy strictly does not enter the velocity, and Eq.~\eqref{eq:split} is exact with $\tilde\varepsilon_n=\Tr[\tilde P_nH]$; the gradient of the dipole energy is already the first term of $\bE\times\tilde{\bm\Omega}_n$. This causes the different sign choice shown in the \emph{semiclassical} rows of Table~\ref{tab:tau0}.

\subsection{Relaxation toward the bare state}\label{sec:rta}

All the formalisms above evolve the state and the occupation separately, relaxing at every instant toward the dressed bands. Up to $\mathcal{O}(\tau^{\geq0})$, every term is a Fermi-surface contribution except the linear anomalous Hall conductivity.
Another phenomenological relaxation-time approximation (RTA) is a relaxation toward the bare $\rho_0 = \sum_n f_n P_n$ (SM Sec.~S6). 
There the dressed state and the occupation no longer separate at $\mathcal{O}(\tau^{N-2})$, which gives a quantum geometric Fermi-sea term $-e\sum_n\int_\bk f_n\sum_{m\neq n}\Delta^a_{mn}\,g^{bc}_{nm}/\varepsilon_{nm}^2$ in the intrinsic second-order conductivity, deviating from the other formalisms, which keep every $\tau^{\geq0}$ term on the Fermi surface~\cite{terada2025problem}.

\section{Discussion and outlook}\label{sec:discussion}
In this work we introduced a dressed state formalism that keeps the occupations and the states separate while remaining fully quantum. With it we uncovered the quantum geometric periodic table, in which the dressed Berry connection determines the field-induced geometric terms at every order of the conductivity, and we provided a cross-formalism check that traces the seemingly disputed intrinsic second-order conductivity to the pumping and the shifted quasi-equilibrium.

The dressed state formalism goes beyond these results. The same recursion holds at optical frequencies, where it gives the injection and shift currents. Our work thus offers a unified and systematic framework for solving nonlinear quantum geometric responses from dc to optical frequencies and could be extended to interacting, disordered, and open systems. Without Bloch bands, $P_{n\bq}$ becomes the projector onto a many-body eigenstate, $f_{n\bq}$ its weight, and $\bq$ the twist of the boundary conditions~\cite{niu1985quantized}. In principle it also applies to nonperturbative, far-from-equilibrium problems~\cite{oka2009photovoltaic}, as long as the equation of the dressed states, Eq.~\eqref{eq:eom}, can be solved. The present work is limited to the current response to a uniform electric field; nonuniform and magnetic fields, as well as magnetization, spin, and other responses, are left for future work.

\begin{acknowledgments}
We thank Yuntao Guan, Tobias Holder, Daniel Kaplan, Jinfei Zhou, Zhen Bi, Muyang Chen, Kamal Das, Yufei Zhao, Wangqian Miao, Diana Golovanova, Hyeonhu Bae, Junkai Wang, and Leheng Chen for helpful discussions. We acknowledge the use of Claude Opus 5.5 (Anthropic) to assist with calculations and derivations and to polish the text. B.Y. acknowledges support from the National Science Foundation (NSF DMREF Award 2522898).
\end{acknowledgments}

\section*{Data availability}
There are no publicly available research data or software supporting this manuscript. Requests for further information or data should be sent to the authors.

\end{document}